\documentclass[aps,twocolumn,showpacs,superscriptaddress,preprintnumbers,nofootinbib,
amsmath,amssymb]{revtex4-1}

\usepackage{graphicx} 
\usepackage{tikz}
\usetikzlibrary{arrows}
\usepackage{multirow}
\usepackage[colorlinks=true,urlcolor=blue,linkcolor=blue,citecolor=blue]{hyperref}
\usepackage[normalem]{ulem}
\usepackage[capitalize]{cleveref}
\usepackage{amsfonts,amssymb}
 
\usepackage{comment}
\usepackage{flushend}

\usepackage[T1]{fontenc} 
\graphicspath{{fig/}}
\usepackage{mathtools}
\usepackage{xcolor}
\usepackage{graphicx}
\usepackage{subfigure}
\usepackage{dcolumn}
\usepackage{bm}

\definecolor{myblue}{RGB}{0, 100, 200}
\definecolor{myred}{RGB}{214, 39, 40}
\definecolor{mygreen}{RGB}{44, 160, 44}
\definecolor{mybrown}{RGB}{123, 64, 26}
\definecolor{mydarkblue}{RGB}{44, 77, 118}

\begin{document} 

\preprint{KEK-QUP-2026-0022, KEK-TH-2892}

\title{Ultralight Vector Boson Constraints from  Supermassive Black Hole Binary OJ 287}

\author{Thomas Schwemberger}
\email{tschwem2@post.kek.jp}
\affiliation{International Center for Quantum-field Measurement Systems for Studies of the Universe and Particles (QUP), High Energy Accelerator Research Organization (KEK), 1-1 Oho, Tsukuba, Ibaraki 305-0801, Japan}

\author{Volodymyr Takhistov}
\email{vtakhist@post.kek.jp}
\affiliation{International Center for Quantum-field Measurement Systems for Studies of the Universe and Particles (QUP), High Energy Accelerator Research Organization (KEK), 1-1 Oho, Tsukuba, Ibaraki 305-0801, Japan}
\affiliation{Theory Center, Institute of Particle and Nuclear Studies (IPNS), High Energy Accelerator Research Organization (KEK), 1-1 Oho, Tsukuba, Ibaraki 305-0801, Japan}
\affiliation{Graduate University for Advanced Studies (SOKENDAI), 1-1 Oho, Tsukuba, Ibaraki 305-0801, Japan}
\affiliation{Kavli Institute for the Physics and Mathematics of the Universe (WPI), UTIAS, The University of Tokyo, Kashiwa, Chiba 277-8583, Japan}

\begin{abstract}
The supermassive black hole (SMBH) binary OJ 287 monitored for over a century  enables sensitive tests of effects that modify its orbital dynamics. We analyze the orbital decay of OJ 287 and compute the dynamical friction exerted on the companion by an ultralight vector (Proca) boson cloud superradiantly sourced by the primary SMBH. We consider the dominant superradiant states, including depletion effects by ionization and boson annihilation. Requiring the dynamical friction power to remain a small fraction of the binary's gravitational wave emission  we derive the maximum vector cloud mass allowed around the primary SMBH at present, independent of the cloud's formation history. Near the most sensitive coupling of each state $M_c/M_{\rm BH}\lesssim 2.2\times10^{-4}$ ($4.0\times10^{-4}$) for the $|1011\rangle$ ($|2122\rangle$) cloud state. For a saturated superradiant cloud in the $|1011\rangle$ state 
our orbital decay analysis excludes vector boson masses
$\mu\simeq(2.3-7.2)\times10^{-22}$~eV, complementing bounds from black hole spin measurements, while the $|2122\rangle$ state probes $\mu\simeq(1.3-1.44)\times10^{-21}$~eV if it is independently populated. In contrast to an ultralight scalar cloud, the faster growing and more compact vector cloud  extends  the reach to lower boson masses and its drag is concentrated at smaller orbital separations. To our knowledge, these are the first observational constraints on ultralight vector clouds from dynamical friction in a supermassive BH binary.
\end{abstract}

\maketitle

\section{Introduction}
 
Ultralight bosons (ULBs) with masses far below the eV scale arise generically in extensions of the Standard Model. These include the QCD axion~\cite{Peccei:1977hh, Weinberg:1977ma, Wilczek:1977pj}, scalars and axion-like particles from string theory constructions~\cite{Svrcek:2006yi, Arvanitaki:2009fg}, and massive vector bosons (dark or hidden photons) associated with additional $U(1)$ gauge symmetries~\cite{Fabbrichesi:2020wbt}. Such $U(1)$ symmetries can appear from string theories and models with extra dimensions~\cite{Coudarchet:2025dfd}, or as remnants of a larger broken gauge group as in Grand Unification~\cite{Langacker:2008yv}, and the associated vector bosons can be naturally light~\cite{Goodsell:2009xc}. Interactions of such vectors with the Standard Model can be feeble, such as through kinetic mixing with the photon~\cite{Holdom:1985ag}. Dark photons are viable dark matter (DM) candidates~\cite{Arias:2012az} and  for masses $\mu\sim10^{-22}$~eV corresponding to kiloparsec-scale de Broglie wavelengths can exhibit the wave behavior characteristic of fuzzy DM~\cite{Hu:2000ke, Hui:2016ltb}. Gravitational probes of ultralight vectors do not require non-gravitational couplings to the Standard Model and thus complement laboratory searches~\cite{Antypas:2022asj}.

Black holes (BHs) offer distinct astrophysical laboratories for probing fundamental physics and the existence of ULBs.
Spinning BHs can amplify ultralight bosonic fields through
superradiance, extracting rotational energy 
from a Kerr BH~\cite{zel1971generation, zel1972amplification,
Misner:1972kx, Starobinskii:1973vzb, Brito:2015oca}. For a massive ULB
field characteristic modes can grow exponentially  forming a macroscopic boson cloud around the
BH~\cite{Damour:1976kh, Detweiler:1980uk, Arvanitaki:2009fg,
Arvanitaki:2010sy,Brito:2015oca}. This mechanism doesn't require cosmological abundance of ULBs.
Thus, rapidly spinning BHs   constrain  bosons
for which superradiance would have reduced their spin below the observed
value within relevant timescales. Such bounds have been derived from
stellar mass BHs  including those observed with gravitational
waves (GWs)~\cite{Ng:2020ruv, Stott:2020gjj}, and from supermassive
BHs~\cite{Davoudiasl:2019nlo, Saha:2022hcd, Cardoso:2018tly},
including the primary BH of OJ~287~\cite{Zu:2020whs, Stott:2020gjj}.
However, the interpretation can be sensitive to uncertainties in  inferred BH spins and to assumptions about the superradiance timescales that depend  on the BH's evolution history, such as accretion and mergers~\cite{Volonteri:2004cf, Zu:2020whs, Nandakumar:2025aex}.

BHs are often found in binary systems  and a companion offers a complementary probe of the cloud and its distribution. Traversing through the cloud the companion experiences dynamical friction   transferring energy to the bosons~\cite{Chandrasekhar:1943ys, Hui:2016ltb, Baumann:2021fkf, Tomaselli:2023ysb, Cao:2024wby}. For a stellar companion this drag is typically small. GRAVITY observations of the S2 orbit around Sgr~A$^*$ supermassive BH at the center of the Milky Way constrain a vector cloud through its gravitational pull, while dynamical friction is found negligible at current precision~\cite{GRAVITY:2023azi}. For a significantly more massive companion in a supermassive BH binary the drag can be  sufficiently large such that the observed orbital decay directly probes the mass of the ULB cloud if it exists, independently of the BH's spin history.

In this work, we show that the orbital decay of OJ~287 constrains ultralight vector clouds around its primary BH, providing to our knowledge the first observational limits on such clouds from dynamical friction in a supermassive BH binary. Century-long optical observations of OJ~287 probe the late inspiral of this candidate binary system and in the eccentric binary model the secondary BH crosses the primary's accretion disk  producing outbursts whose timing constrains the orbital evolution~\cite{1988ApJ...325..628S, 1997ApJ...484..180S, Valtonen:2016awd, Dey:2018mjg}. Flare timing has been used to bound a DM spike around the primary~\cite{Alachkar:2022qdt}. Claimed potential excess in orbital energy loss attributed to such a DM spike~\cite{2024ApJ...962L..40C} was not supported by a subsequent analysis, which found the timing consistent with relativistic orbital decay~\cite{Deb:2025raq}. This agreement was employed to constrain superradiant scalar clouds from dynamical friction~\cite{Ding:2025nxe}.  
At the same boson and BH masses the dominant superradiant vector mode grows faster than the leading scalar mode, extending the reach to lighter bosons  and with a more compact distribution, which changes where along the eccentric orbit the drag is strongest~\cite{Baryakhtar:2017ngi, East:2017ovw, Baumann:2019eav}. The orbital decay restricts the present day mass of the vector cloud without assuming an initial BH spin or a cloud formation history, including for boson masses where spin-down provides no constraints. Modeling cloud growth and depletion, we then translate this limit into constraints on the vector boson mass.

\section{Superradiant Vector  Clouds}

Superradiance allows waves to extract rotational energy from a spinning
body and thereby grow in amplitude, as shown for rotating cylinders 
~\cite{zel1971generation,zel1972amplification} and Kerr BHs 
~\cite{Misner:1972kx,Bekenstein:1973mi,Starobinskii:1973vzb}.
In the ``BH bomb'' scenario a surrounding mirror returns the waves to
the BH, where repeated amplification can drive exponential growth
~\cite{Press:1972zz,Cardoso:2004nk}. For a massive boson  field  the
mass term naturally confines the waves  giving rise to quasi-bound
states analogous to those of the hydrogen atom in the weak binding
limit~\cite{Damour:1976kh,Zouros:1979iw,Detweiler:1980uk,Dolan:2007mj,
Arvanitaki:2010sy,Brito:2015oca,Endlich:2016jgc}.

 Massive vector (Proca) fields admit quasi-bound states around Schwarzschild
BHs~\cite{Rosa:2011my}. Around Kerr BHs these states can undergo
a superradiant instability as shown by perturbative calculations
~\cite{Pani:2012vp,Pani:2012bp} and time-domain evolutions
~\cite{Witek:2012tr,East:2017mrj}. Nonlinear simulations have
studied the growth of the vector cloud through saturation as the
BH spins down~\cite{East:2017ovw,East:2018glu}. The Proca equation
on a Kerr background is separable~\cite{Frolov:2018ezx,Dolan:2018dqv}.
We consider a massive vector field with negligible self-interactions
and negligible couplings to other fields apart from gravity. In the
scalar case, self-interactions can alter both the evolution of the
cloud~\cite{Baryakhtar:2020gao,Omiya:2022gwu} and its equilibrium
configuration~\cite{Chia:2022udn}. For dark photons, for example,  kinetic mixing with the photon can affect the cloud evolution~\cite{Siemonsen:2022ivj}.
Throughout this work, we use units $c=\hbar=G=1$ and follow the notation of Ref.~\cite{Baumann:2019eav} for the Proca field.

The vector cloud is governed by the gravitational coupling $\alpha=M_{\rm BH}\mu$ that is the ratio of the
BH gravitational radius $r_g=M_{\rm BH}$ to the reduced Compton
wavelength of a boson of mass $\mu$. For $\alpha\ll1$, the quasi-bound
states have a hydrogen-like spectrum, with frequencies
$\operatorname{Re}\omega\simeq\mu(1-\alpha^2/2n^2)$ for principal
quantum number $n$. The frequencies also have a small imaginary component that determines
the growth or decay rate\footnote{For a mode proportional to $e^{-i\omega t}$  the field
amplitude grows at rate $\Gamma=\operatorname{Im}\omega$ and the
occupation number at $2\Gamma$. Following analysis of Ref.~\cite{Ding:2025nxe} 
we consider $\Gamma^{-1}$ per occupation e-fold as a conservative estimate
of the cloud growth time. Using $(2\Gamma)^{-1}$ halves the estimated
time to reach a given occupation.}~\cite{Detweiler:1980uk,Baumann:2019eav}.
The gravitational Bohr radius is $r_c=1/(\mu\alpha)=r_g/\alpha^2$ 
and a state with principal quantum number $n$ extends to
$r\sim n^2r_c$. Since the quanta are bosons, a single state can
acquire a macroscopic occupation and admits a classical field description.

The fastest growing vector state is the hydrogen-like $1s$ state $|1011\rangle$, with orbital angular momentum $\ell=0$ and total angular momentum $j=1$. Unlike the dominant scalar $2p$ state  it has no centrifugal barrier  since the angular momentum extracted from the BH is carried by the intrinsic spin of the field rather than by orbital motion~\cite{Baumann:2019eav}. Its larger overlap with the horizon yields a faster growth rate, $\Gamma\propto\mu\alpha^6$ versus $\mu\alpha^8$ for the scalar~\cite{Detweiler:1980uk,Baryakhtar:2017ngi,Baumann:2019eav}, as well as a more compact cloud.

\begin{figure}[t]
    \centering
    \includegraphics[width=\linewidth]{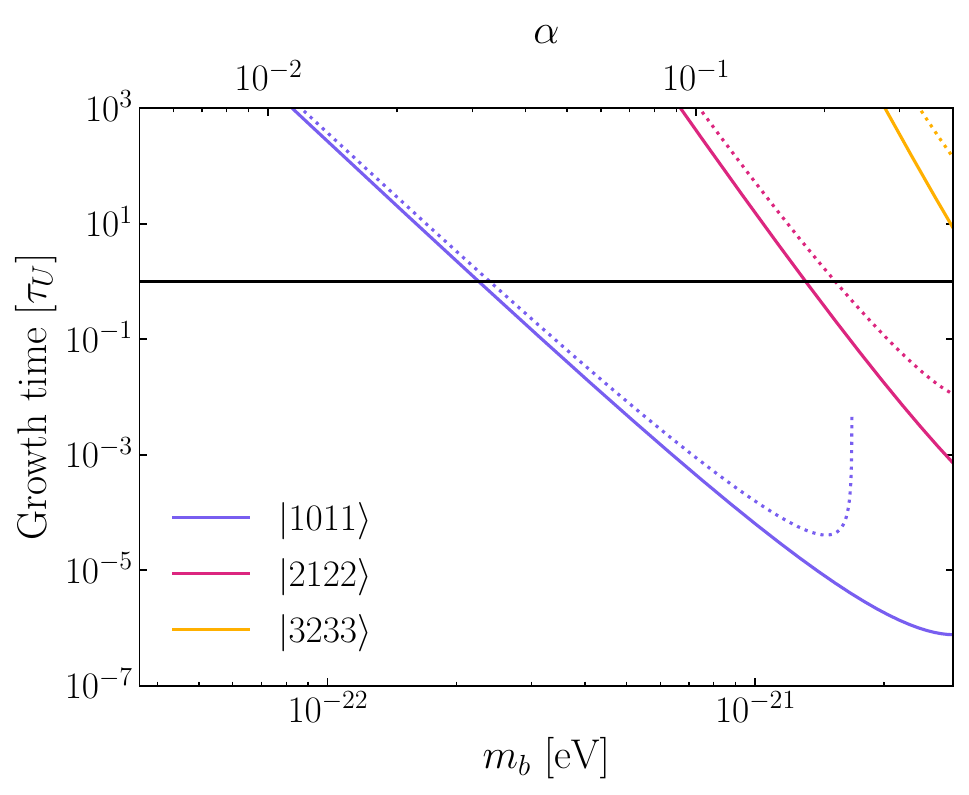} 
    \caption{
   Superradiant growth time  for each vector mode to reach macroscopic
occupation around the OJ~287 primary  in units of the age of the
Universe $\tau_U$, for initial spin $\chi_i=1$ (solid) and $\chi_i=0.75$ (dotted). For the solid curves $\tau$ falls below $\tau_U$
at $\alpha\simeq0.03$ for $|1011\rangle$ and at $\alpha\simeq0.18$
for $|2122\rangle$. The $|3233\rangle$ growth time exceeds $\tau_U$
throughout the range shown.  Curves end where the superradiance condition $\omega < m\Omega_H$ fails for the given spin.}
    \label{fig:growth_time}
\end{figure}

\subsection{Superradiant Growth}

The superradiant growth depends on the dimensionless BH spin $\chi=J/M_{\rm BH}^2$ where $J$ is the angular momentum.
 The outer BH horizon is at $r_+=r_g\big(1+\sqrt{1-\chi^2}\big)$, and the horizon angular velocity is $\Omega_H=\chi/(2r_+)$. We denote dimensionless quantities by a tilde, e.g. $\tilde r_+=r_+/r_g=1+\sqrt{1-\chi^2}$. The primary BH of OJ~287 has $\chi=0.381\pm0.004$~\cite{Dey:2018mjg}.

 We consider vector cloud states  labeled by $|n\ell jm\rangle$, where $n$ is the principal quantum number, $\ell$ the orbital angular momentum, $j$ the total angular momentum  and $m$ its projection along the BH spin axis.  In the hydrogen-like atom description limit the growth rate of a Proca state is~\cite{Baumann:2019eav}
\begin{equation}\label{eq:growth}
  \Gamma_{n\ell jm}=2\tilde r_+\,C_{n\ell j}\,g_{jm}(\chi,\alpha,\omega) \big(m\Omega_H-\omega_{n\ell jm}\big) \alpha^{2\ell+2j+5}~,
\end{equation}
with
\begin{equation}
  \begin{split}
  C_{n\ell j}={}&\frac{2^{2\ell+2j+1}(n+\ell)!}{n^{2\ell+4}(n-\ell-1)!}\left[\frac{\ell!}{(\ell+j)! (\ell+j+1)!}\right]^2\\
  &\times\left[1+\frac{2(1+\ell-j)(1-\ell+j)}{\ell+j}\right]^2~,
  \end{split}
\end{equation}
where
\begin{equation}
  g_{jm}(\chi,\alpha,\omega)=\prod_{k=1}^{j}\Big[k^2(1-\chi^2)+\big(m\chi-2r_+\omega\big)^2\Big]~,
\end{equation}
and $m\Omega_H-\omega=(\mu/\alpha)\big[m\chi/(2\tilde r_+)-\alpha+\mathcal{O}(\alpha^3)\big]$. The state grows for $\Gamma_{n\ell jm}>0$  when the superradiance condition $\omega_{n\ell jm}<m\Omega_H$ is satisfied.

At leading order, setting $m\Omega_H= {\rm Re}~\omega\simeq\mu$ gives the spin at which growth of a mode with azimuthal number $m$ saturates,
\begin{equation}\label{eq:sat_spin}
  \chi_{\rm sat}=\frac{4m\alpha}{m^2+4\alpha^2}~.
\end{equation}
Inverting Eq.~\eqref{eq:sat_spin} gives the largest coupling for which the mode is superradiant at spin $\chi$,
\begin{equation}\label{eq:alpha_max}
  \alpha^{(m)}(\chi)=\frac{m}{2\chi}\Big(1-\sqrt{1-\chi^2}\Big)=m\Omega_H r_g~.
\end{equation}
For $\alpha>\alpha^{(m)}(\chi)$  the mode is not superradiant at present and cloud formed earlier at higher spins can decay through absorption by the BH.

To reach saturation  the cloud must grow from a small number of vector quanta by $\ln N_{\max}\simeq\ln(\Delta\chi M_{\rm BH}^2)$ e-folds, where $N_{\max}$ is the number of bosons needed to extract the BH spin $\Delta\chi$~\cite{Arvanitaki:2010sy}. Using the initial growth rate and the conservative e-folding time adopted above, we estimate the growth time as
\begin{equation}\label{eq:growth_time}
  \tau\sim\frac{\ln(\Delta\chi M_{\rm BH}^2)}{\Gamma_{n\ell jm}}~.
\end{equation}
The timescale is set by the initial growth rate, since feedback from the spin-down is negligible until the cloud is macroscopic.

Fig.~\ref{fig:growth_time} shows $\tau$ in units of the age of the
Universe  $\tau_U$  for initial BH spins $\chi_i=1$ (solid curves)
and $\chi_i=0.75$ (dotted curves). A lower initial spin reduces the
maximum coupling for superradiant growth of each mode.

\subsection{Vector Cloud States}
\label{sec:states}

Adopting ``hydrogen atom'' description  the bound states of a massive
vector field are labeled by $|n\ell jm\rangle$, where $n$ is the
principal quantum number, $\ell$ is the orbital angular momentum, $j$
is the total angular momentum, and $m$ is its projection along the BH
spin axis~\cite{Baryakhtar:2017ngi,Baumann:2019eav}. Adding the
intrinsic spin of the field to its orbital angular momentum gives
$|\ell-1|\leq j\leq\ell+1$. Thus a vector can carry $m=1$ even for
$\ell=0$, whereas a scalar with $m=1$ requires $\ell\geq1$. The
fastest growing vector state $|1011\rangle$  has $\ell=0$ and carries
its angular momentum entirely through the spin of the field at this
order. We also consider $|2122\rangle$ that is a fast growing state
with $m=2$. Both states have $j=\ell+1$ and
belong to the electric polarization set of the Proca
field~\cite{Dolan:2018dqv,Baumann:2019eav}.

In the non-relativistic regime, $\alpha \ll 1$, the field oscillates at a frequency close to the
boson mass $\mu$. This can be factored out considering 
spatial components of the real Proca field as~\cite{Baryakhtar:2017ngi}
\begin{equation}\label{eq:proca_nr}
  A_i(t,\mathbf{r}) =
  \frac{1}{\sqrt{2\mu}}
  \left[\Psi_i(t,\mathbf{r})\,e^{-i\mu t}+{\rm c.c.}\right],
\end{equation}
where $\Psi_i$ varies on timescales much longer than $\mu^{-1}$.
At leading order, each Cartesian component $\Psi_i$ obeys the
Schr\"odinger-like equation in the Newtonian potential of the primary BH.
The characteristic radial scale is the gravitational Bohr radius
$r_c=(\mu\alpha)^{-1}$. The Lorenz condition fixes the temporal
component $A^0$, whose amplitude on the cloud scale is suppressed by
a factor of order $\alpha$ relative to the spatial field.

For spinning BHs, the Proca equation on the Kerr spacetime admits a separable
form~\cite{Frolov:2018ezx,Krtous:2018bvk,Dolan:2018dqv}. In the far
region, the leading positive frequency part of the spatial field for
an electric mode is~\cite{Baumann:2019eav}
\begin{equation}\label{eq:proca_field}
  A_i^{(+)} =
  \mathcal{A}_0 \frac{R^{\rm far}_0(\varrho)}{r}
  \left(r \partial_iY_{jm}-\lambda_0Y_{jm}\hat r_i\right)
  e^{-i\omega t},
\end{equation}
where $r$ is the physical radius, $\varrho= 2r/(n r_c)$, $\omega$ is the mode frequency and $Y_{jm}$ are spherical harmonics. The cloud mass $M_c$ determines
the normalization $\mathcal{A}_0$ as described below. 

The leading angular eigenvalue satisfies
$\lambda_0(\lambda_0-1)=j(j+1)$. Its two roots, $\lambda_0=-j$ and
$\lambda_0=j+1$, correspond to $\ell=j-1$ and $\ell=j+1$,
respectively. For both states considered here, $\lambda_0=-j$, and
the angular dependence in Eq.~\eqref{eq:proca_field} reduces to a
single vector spherical harmonic 
\begin{equation}
  r \partial_iY_{jm}+jY_{jm}\hat r_i
  =\sqrt{j(2j+1)} Y_i^{j-1,jm}.
\end{equation}
The leading far region radial solution is~\cite{Baumann:2019eav}
\begin{equation}
R^{\rm far}_0(\varrho)\propto\varrho^{\ell+1}e^{-\varrho/2}\,U(\ell+1-n,\,2\ell+2,\,\varrho),
\end{equation}
where  
 $U$ is the confluent hypergeometric function of the second
kind and we have used the hydrogen-like eigenvalue $\nu=n$. Both states
have $n=\ell+1$, so $U(0,2\ell+2,x)=1$. The radial field amplitude
$R^{\rm far}_0/r$ is therefore proportional to $e^{-r/r_c}$ for
$|1011\rangle$ and to $(r/r_c)e^{-r/(2r_c)}$ for $|2122\rangle$.

The angular dependence determines how the traversing secondary BH samples each
cloud state. For $|1011\rangle$  the vector spherical harmonic is a
constant polarization vector times $Y_{00}$. For $|2122\rangle$ 
the maximal projection $m=j=2$ selects orbital and spin projections
$m_\ell=m_s=1$, so the angular dependence is $Y_{11}$ times a
constant polarization vector. 

Since the leading non-relativistic
energy density is $\rho\simeq\mu\sum_i|\Psi_i|^2$, the corresponding
density profiles are 
\begin{equation}\label{eq:densities}
  \rho \propto
  \begin{cases}
    e^{-2r/r_c}~, & {\rm for~   state}~|1011\rangle~, \\[4pt]
    (r/r_c)^2\, e^{-r/r_c}\sin^2\theta~, & {\rm for~   state}~|2122\rangle~.
  \end{cases}
\end{equation}
where $\theta$ is measured from the primary spin axis. At this considered order 
the $|1011\rangle$ density is spherical. The $|2122\rangle$ density
peaks in the equatorial plane at fixed radius and vanishes on the
spin axis, resulting in its drag being sensitive to the orientation of the
secondary BH's eccentric orbit.

\begin{figure}[t]
    \centering
    \includegraphics[width=\linewidth]{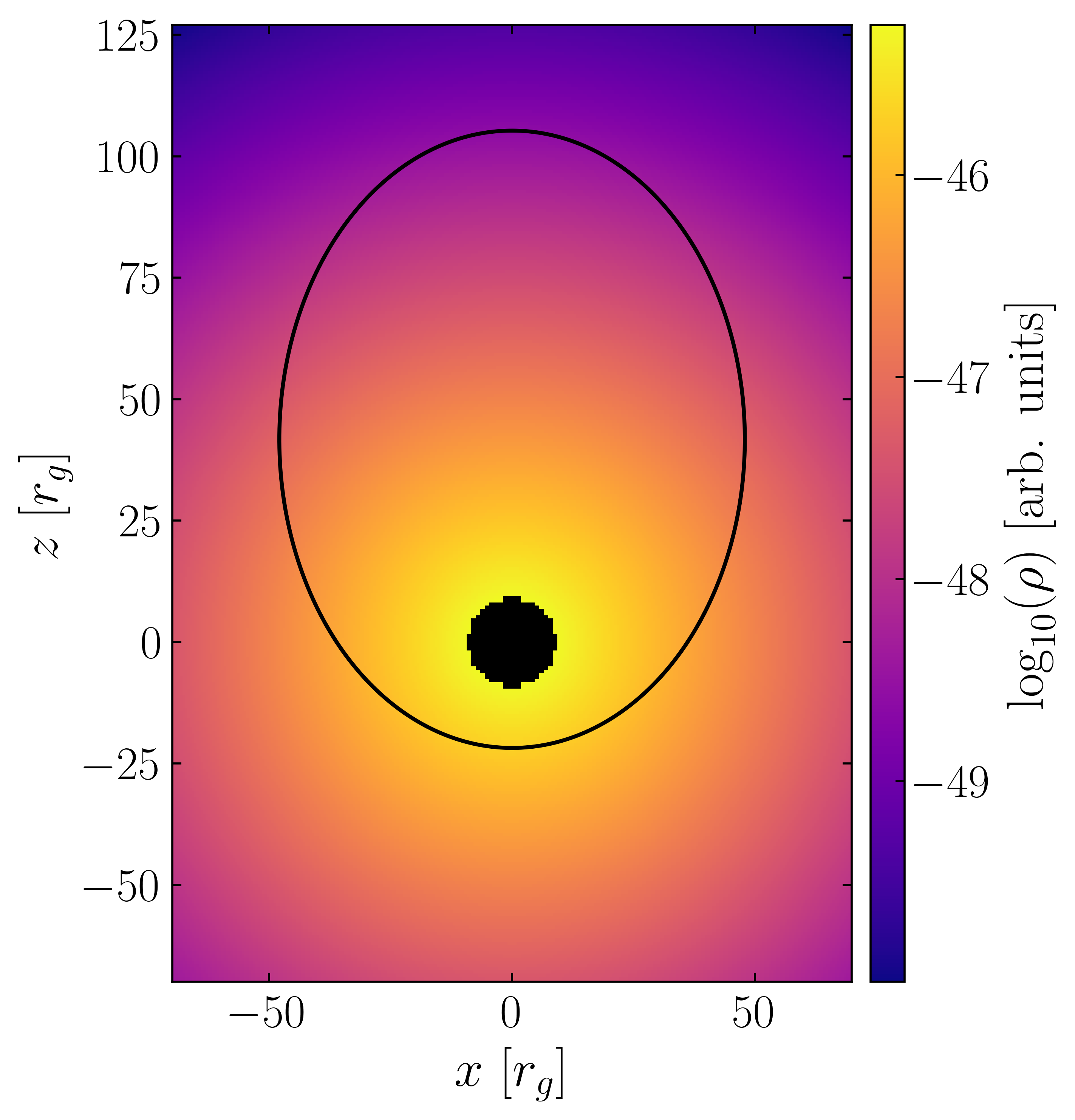}
 \caption{Energy density of the $|1011\rangle$ Proca field cloud state for $\alpha=0.1$, shown in the plane containing the primary BH spin axis with the orbit of the OJ~287 secondary BH overlaid. Distances are in units of $r_g = M_{\rm BH}$. The central region $r<r_g/\alpha$, where the far region radial solution is not valid is excluded. The density is shown in arbitrary units, with the overall amplitude determined by the cloud mass $M_c$.}
    \label{fig:proca_density}
\end{figure}

\subsection{Cloud Energy Density}

The energy density of a Proca cloud is not simply the squared field amplitude, unlike for a scalar field. Considering signature $(-,+,+,+)$, the Proca stress-energy tensor is
\begin{equation}
  T_{\mu\nu} = F_{\mu\alpha}F_{\nu}^{\ \alpha} + \mu^2 A_\mu A_\nu
  - g_{\mu\nu}\left(\frac{1}{4}F_{\alpha\beta}F^{\alpha\beta} + \frac{1}{2}\mu^2 A_\alpha A^\alpha\right),
\end{equation}
where $F_{\mu\nu}=\partial_\mu A_\nu-\partial_\nu A_\mu$ is the field strength. The secondary BH orbits at around $R_2\simeq(20-100)~r_g$ in comparison with gravitational radius of the primary $r_g = M_{\rm BH}$ (see Tab.~\ref{tab:ojparam}). Thus, flat spacetime approximation is reasonable
for the calculation of dynamical friction. 

The resulting energy density is then
\begin{equation}\label{eq:proca_energy_density}
  \rho = T_{00} = \frac{1}{2}\left(|\mathbf{E}|^2 + |\mathbf{B}|^2 + \mu^2|\mathbf{A}|^2 + \mu^2\Phi^2\right),
\end{equation}
with $\Phi = A^0$ and the electric-like and magnetic-like fields
\begin{equation}
  \mathbf{E} = -\partial_t\mathbf{A} - \nabla\Phi~, \qquad \mathbf{B} = \nabla\times\mathbf{A}~.
\end{equation}
For the complex mode of Eq.~\eqref{eq:proca_field}, we use the time-averaged energy density.

The temporal component is not independent. Taking the divergence of the Proca equation  $\nabla_\mu F^{\mu\nu}=\mu^2A^\nu$  gives the Lorenz condition $\nabla_\mu A^\mu=0$ since $\nabla_\nu \nabla_\mu F^{\mu\nu}$ vanishes by anti-symmetry. In flat spacetime and for the $\propto e^{-i\omega t}$ time dependence of Eq.~\eqref{eq:proca_field} this leads to
\begin{equation}
  -i\omega\Phi + \nabla\cdot\mathbf{A} = 0 \quad\Longrightarrow\quad \Phi = -\frac{i}{\omega}\,\nabla\cdot\mathbf{A}~.
\end{equation}
The electric-like field is therefore
\begin{equation}
  \mathbf{E} = i\omega\mathbf{A} + \frac{i}{\omega}\,\nabla(\nabla\cdot\mathbf{A})~,
\end{equation}
and $\mathbf{B}$ follows directly from Eq.~\eqref{eq:proca_field}. On the scale of the cloud $\nabla\sim r_c^{-1}=\mu\alpha$ and $\omega\simeq\mu$. Thus, the gradient term in $\mathbf{E}$, the magnetic-like field\footnote{Here $\mathbf{B}=\nabla\times\mathbf{A}$ is the magnetic-like field of the electric class of modes and not magnetic polarization class ($j=\ell$) that we do not include.}  and $\Phi$ contribute corrections of $\mathcal{O}(\alpha^2)$ to $\rho$. At leading order   $\rho\simeq\mu^2|\mathbf{A}|^2$, which reproduces the profiles of Eq.~\eqref{eq:densities}. We   evaluate the full expression of Eq.~\eqref{eq:proca_energy_density}. These corrections introduce a modification to the $|1011\rangle$ density that otherwise remains nearly spherical, consistent with numerical analyses~\cite{East:2017ovw}.

The amplitude $\mathcal{A}_0$ is determined by normalizing the total energy of the cloud to its mass 
\begin{equation}
  M_c = \int \rho  d^3x~.
\end{equation}
Far from the BH, and neglecting the near and intermediate regions this gives~\cite{Baumann:2019eav}
\begin{equation}\label{eq:proca_norm}
  \mathcal{A}_0^{(nj)} = \frac{(-1)^{n-j}}{n}\left[\frac{2\alpha M_c}{\mu\, j(2j+1)\,(n+j-1)!\,(n-j)!}\right]^{1/2}.
\end{equation}
Since the field is evaluated including the intermediate region  we instead normalize this numerically as  described in App.~\ref{sec:norm}. As a characteristic value we consider $M_c\simeq \alpha M_{\rm BH}$, which corresponds to an approximate mass of a saturated cloud grown from a maximally spinning BH~\cite{Brito:2014wla, East:2017ovw}. 

In Fig.~\ref{fig:proca_density} we display the resulting density for $\alpha=0.1$, together with the orbit of OJ~287.
Since density $\rho$  and hence the dynamical friction power  scale linearly with $M_c$ the results for any other cloud mass can be considered by rescaling. Below, we show that this can be used to bound the mass of a potential cloud at present time.  

\section{Dynamical Friction in OJ 287}

\subsection{Supermassive Black Hole Binary OJ 287}
\label{sec:OJ287}

The optical record of the blazar OJ~287 spans more than a century.
We adopt the widely studied precessing binary model for OJ~287, which
hosts a compact supermassive BH binary with an unusually massive
primary~\cite{Valtonen:2016awd,Dey:2018mjg}.
In this model the secondary BH crosses the primary's accretion disk
twice per orbit, producing the characteristic pairs of outbursts
that recur approximately every 12~yrs~\cite{1988ApJ...325..628S,1997ApJ...484..180S,Valtonen:2016awd}.
In Tab.~\ref{tab:ojparam} we list  OJ 287 system parameters adopted in this work. Most of these are
inferred from a fit to the outburst times through the 2015
flare~\cite{Dey:2018mjg}. Subsequent Spitzer observations were consistent
with the predicted timing of the 2019 flare~\cite{Laine:2020dnr}.
We note, however, that the primary mass and the interpretation of the 2022 observations
remain debated~\cite{Komossa:2023jdu,Chitan:2026wpe}.
Following analysis of Ref.~\cite{Ding:2025nxe}, we assume a polar orbit, with the
orbital angular momentum perpendicular to the primary spin
($\iota=90^\circ$)~\cite{Valtonen:2013spa}.

The orbital decay of OJ~287 is driven by relativistic GW emission. The orbit-averaged GW power is~\cite{Peters:1964zz}
\begin{equation}
\langle P_{\rm GW}\rangle = \frac{32}{5}\frac{m_r^2 M_t^3}{a^5} (1-e^2)^{-7/2}\left(1+\frac{73}{24}e^2+\frac{37}{96}e^4\right),
\label{eq:PGW}
\end{equation}
where $m_r=M_{\rm BH}M_2/(M_{\rm BH}+M_2)$ is the reduced mass and $M_t=M_{\rm BH}+M_2$ is the total binary mass. For the parameters in Tab.~\ref{tab:ojparam} the orbit-averaged GW
power is $\langle P_{\rm GW}\rangle\simeq2.6\times10^{41}$~W.

\begin{table}[t]
\centering
\begin{tabular}{    l | c | c    } 

 \hline\hline
 Parameters & Value & Ref. \\
 \hline
 Primary SMBH mass $(10^{10}M_{\odot})$   &  $1.8348 \pm 0.0008$ & \cite{Dey:2018mjg} \\
 Secondary SMBH mass $(10^8M_{\odot})$ &  $1.5013 \pm 0.0025$ & \cite{Dey:2018mjg}\\
 Eccentricity $e$ & $0.657 \pm 0.001$ & \cite{Dey:2018mjg}\\
 Precession angle per period $\Delta \vartheta$   & $38.62^\circ \pm 0.01^\circ$ & \cite{Dey:2018mjg}\\
 Obs.-frame orbital period $T_{\rm obs}$ (yr) & $12.062 \pm 0.007$ & \cite{Dey:2018mjg}\\
 Orbital period decay rate $\Dot{T}$ & $-0.00099 \pm 0.00006$ & \cite{Dey:2018mjg}\\
 Spin of the primary SMBH $\chi$ & $0.381 \pm 0.004$ & \cite{Dey:2018mjg}\\
 Semi-major axis $a$ (pc) & $0.056$ & \cite{1997ApJ...481L...5V}\\
 Inclination angle of orbit plane & $90^{\circ}$ & \cite{Valtonen:2013spa}\\ 
 \hline \hline
\end{tabular}
\caption{Parameters characterizing OJ~287 supermassive BH binary adopted in this work. An earlier timing fit gave $\chi=0.313\pm0.01$ for the primary
BH~\cite{Valtonen:2016awd}. We adopt the revised estimate
$\chi=0.381\pm0.004$~\cite{Dey:2018mjg} throughout. }
\label{tab:ojparam}
\end{table}

 \subsection{Dynamical Friction}

As the secondary BH of mass $M_2$ traverses the cloud  it experiences  a gravitational drag force acting as dynamical friction~\cite{Chandrasekhar:1943ys}. We consider non-relativistic, wave-like description~\cite{Hui:2016ltb}
\begin{equation}\label{eq:Fdf}
  F_{\rm DF} = \frac{4\pi M_2^2 \rho}{v^2} C_\Lambda(\xi,k r_\Lambda)~,
\end{equation}
where $\rho$ is the local energy density of the cloud, $\xi = M_2\mu/v$, $k=\mu v$ and $r_\Lambda$ is an effective cutoff scale representing the smaller of the size of the orbit  and the size of the cloud. We approximate the speed of the secondary BH relative to the cloud by its Keplerian orbital speed $  v^2 = M_t\left(2/R_2-1/a\right) $ 
where $R_2$ is the separation between the secondary and the primary BH, $a$ is the semi-major axis, $M_t=M_{\rm BH}+M_2=(1+q)M_{\rm BH}$ is the total mass, and $q=M_2/M_{\rm BH}$ is the mass ratio. 

For the parameters considered here $\xi\ll1$, and to leading order in $\xi$ the Coulomb logarithm becomes~\cite{Hui:2016ltb}
\begin{equation}
  C_\Lambda(kr_\Lambda)=\mathrm{Cin}(2 kr_\Lambda)+\frac{\sin(2 kr_\Lambda)}{2kr_\Lambda}-1~,
\end{equation}
with $\mathrm{Cin}(s)=\int_0^s (1-\cos t) dt/t$. The instantaneous power dissipated by dynamical friction is $P_{\rm DF}=F_{\rm DF} v$.

For an eccentric orbit with  eccentricity $e$, the separation between the secondary and the primary BH can be written as $R_2=a(1-e\cos\mathcal{E})$, where $\mathcal{E}$ is the eccentric anomaly.  The cutoff is then given by~\cite{Zhang:2019eid}
\begin{equation}\label{eq:krL}
  kr_\Lambda =
  \begin{cases}
    \sqrt{x_p} \dfrac{(1-e\cos\mathcal{E})^{3/2}}{\sqrt{1+e\cos\mathcal{E}}}~,
      & x_p\le x_{97}~,\\[8pt]
    \dfrac{x_{97}}{\sqrt{x_p}} \dfrac{(1-e\cos\mathcal{E})^{3/2}}{\sqrt{1+e\cos\mathcal{E}}}~,
      & x_p>x_{97}~,
  \end{cases}
\end{equation}
where $x_p=r_p/r_c$ is the periapsis distance $r_p=a(1-e)$ in units of the Bohr radius $r_c$, and $x_{97}=r_{97}/r_c$, with $r_{97}$ the radius enclosing 97\% of the cloud mass.

We consider coordinates centered on the primary BH  with the $z$-axis along its spin. The position of the secondary is given by
\begin{equation}
  \begin{aligned}
    x &= R_2\sin(\phi_2+\psi)~,\\
    y &= R_2\cos(\phi_2+\psi)\cos\iota~,\\
    z &= R_2\cos(\phi_2+\psi)\sin\iota~,
  \end{aligned}
\end{equation}
where $\phi_2$ is the orbital phase measured from periapsis (i.e. true anomaly), $\psi$ is the orientation of the periapsis within the orbital plane (for $\iota=90^\circ$, the angle from the primary spin axis to periapsis), and $\iota$ is the orbital inclination, as listed in Tab.~\ref{tab:ojparam}. The polar angle $\theta_2$ of the secondary relative to the spin axis therefore satisfies $\cos\theta_2=\cos(\phi_2+\psi)\sin\iota$. 

Along the orbit, the true anomaly $\phi_2$ is related to the eccentric anomaly $\mathcal E$ by
\begin{equation}
  \cos\phi_2=\frac{\cos\mathcal E-e}{1-e\cos\mathcal E}~,\qquad
  \sin\phi_2=\frac{\sqrt{1-e^2} \sin\mathcal E}{1-e\cos\mathcal E}~.
\end{equation}
We take the orbit to be Keplerian within each period. The nearly spherical $|1011\rangle$ cloud does not strongly depend on $\psi$, whereas the drag from the anisotropic $|2122\rangle$ cloud depends on the periapsis orientation.
Given the precession angle per period $\Delta\vartheta \simeq 38.6^\circ$  the periapsis precesses through a full cycle in $\simeq 9.3$ orbits corresponding to $\simeq 112$ years in the observer frame, within the century-long observational record. We account for this by averaging uniformly over $\psi$.

The power of dynamical friction averaged over one orbital period at fixed $\psi$ is then
\begin{equation}\label{eq:average_power}
  \langle P_{\rm DF}\rangle_{\rm orb}(\psi)
  = \frac{1}{T}\int_0^{2\pi} P_{\rm DF}\big(R_2(\mathcal E),\theta_2(\mathcal E)\big)\,\frac{dt}{d\mathcal E}\,d\mathcal E~,
\end{equation}
with
\begin{equation}
  \frac{dt}{d\mathcal E} = \sqrt{\frac{a^3}{M_t}}\,(1-e\cos\mathcal E)~,
\end{equation}
where $T=2\pi\sqrt{a^3/M_t}$ is the orbital period in the BH binary's
rest frame. Since both densities depend on $\theta_2$ only through $\cos^2\theta_2$, and the orbit is symmetric under $\phi_2\to-\phi_2$, the average over $\psi$ reduces to
\begin{equation}
  \langle P_{\rm DF}\rangle
  = \frac{2}{\pi}\int_0^{\pi/2}
    \langle P_{\rm DF}\rangle_{\rm orb}(\psi)\,d\psi~.
\end{equation}

The observed flare timing is consistent with the predictions of the relativistic binary model, which includes orbital decay due to GW emission~\cite{Laine:2020dnr,Deb:2025raq}. Given this agreement, and following Refs.~\cite{Deb:2025raq,Ding:2025nxe}, we require that the power dissipated by dynamical friction does not alter the general relativistic GW prediction at the percent level, implying the condition
\begin{equation} \label{eq:Plim}
   \langle P_{\rm DF}\rangle < P_{\rm lim}=10^{-2} \langle P_{\rm GW}\rangle \simeq 2.6\times10^{39}~{\rm W}. 
\end{equation}

\section{Cloud Survival in Binary}

A binary companion can play a key role in cloud's evolution and cause its depletion  through tidal disruption~\cite{Cardoso:2020hca}, ionization~\cite{Baumann:2021fkf,Tomaselli:2023ysb}, resonant transitions between cloud levels~\cite{Baumann:2018vus,Baumann:2019ztm,Tomaselli:2024bdd,Tomaselli:2025jfo}  and the termination of superradiance~\cite{Tong:2022bbl,Fan:2023jjj,Zhu:2024bqs}. We assess these effects for OJ~287 below.

\subsection{Resonant Transitions}

During inspiral the companion's tidal perturbation contains harmonics
of the mean orbital frequency $\bar\Omega=2\pi/T$. As the orbit
shrinks, a harmonic can sweep through the energy gap between two bound
cloud states and drive a resonant transition 
~\cite{Baumann:2018vus,Zhang:2019eid}. Near an isolated crossing the
de-tuning varies approximately linearly with time  and the population
transfer can be described by a Landau-Zener transition
~\cite{Baumann:2019ztm}. Its efficiency depends on the coupling
between the states and the rate at which the orbit sweeps through
resonance.

The resulting fate of the transferred boson population depends on the final state.
Transfer to another growing or long-lived state redistributes the
cloud, while transfer to a decaying state with $\omega_b>m_b\Omega_H$
allows the primary BH to absorb part of the population
~\cite{Baumann:2019ztm,Berti:2019wnn}. The resulting depletion depends
on the coupling between the states, the decay rate of the final state,
and the backreaction on the orbit~\cite{Takahashi:2023flk,Tomaselli:2024bdd}.The cloud can also be disrupted once the companion approaches its Bohr radius~\cite{Berti:2019wnn,Tong:2022bbl}. For vector clouds, Refs.~\cite{Cao:2024wby,Yang:2025gmy} found that these transitions are subdominant to ionization for the fastest growing mode, which we discuss below. We estimate them for OJ~287 using the formalism of Ref.~\cite{Baumann:2019ztm} with the Proca spectrum of Ref.~\cite{Baumann:2019eav}.

For a companion at position $\vec R_2$ relative to the primary, the perturbing potential is~\cite{Baumann:2019ztm}
\begin{equation}\label{eq:V_star}
\begin{split}
  V_2(t,\vec r)=&-\sum_{\ell'=0}^{\infty}\sum_{m'=-\ell'}^{\ell'} \frac{4\pi q\alpha}{2\ell'+1} Y_{\ell'm'}(\hat R_2)\\
  &\times Y^*_{\ell'm'}(\theta,\phi) F(r)~,
\end{split}
\end{equation}
with
\begin{equation}
  F(r)=
  \begin{cases}
    \dfrac{r^{\ell'}}{R_2^{\ell'+1}}\,\Theta(R_2-r)+\dfrac{R_2^{\ell'}}{r^{\ell'+1}}\,\Theta(r-R_2)~, & \ell'\neq1~,\\[8pt]
    \left(\dfrac{R_2}{r^2}-\dfrac{r}{R_2^2}\right)\Theta(r-R_2)~, & \ell'=1~,
  \end{cases}
\end{equation}
where $\Theta$ is the Heaviside function and the $\ell'=1$ term accounts for the acceleration of the primary BH's frame. The perturbation mixes the cloud states through the matrix elements leading to transition
\begin{equation}
  \eta_{n\ell jm}=\langle n\ell jm|V_2|1011\rangle=\int d^3x \Psi^{*}_{i, n\ell jm} V_2  \Psi^{i}_{1011}~,
\end{equation}
with the normalized spatial profiles of Eq.~\eqref{eq:proca_field}. For transitions from $|1011\rangle$ to states with orbital angular
momentum $\ell=2$  the angular selection rules allow only the
quadrupole term $\ell'=2$ in Eq.~\eqref{eq:V_star} 
~\cite{Baumann:2019ztm}. The lowest such states have $n=3$.
Within this class we consider the decaying states
$|32j(-1)\rangle$ with $j=1,2,3$.

Away from resonance the two-level system is described by~\cite{Baumann:2019ztm}
\begin{equation}
  H=
  \begin{pmatrix}
    E_a+i\Gamma_a & \eta^* \\
    \eta & E_b+i\Gamma_b
  \end{pmatrix}~,
\end{equation}
where $E_{a,b}$, $\Gamma_{a,b}$ and $m_{a,b}$ are the energies, rates and azimuthal numbers of $|1011\rangle$ ($a$) and the transition state ($b$). Mixing reduces the growth rate of the initially occupied state
\begin{equation}
  \Gamma_{\rm transfer}\simeq\frac{(\Gamma_a-\Gamma_b)\,|\eta|^2}{\big[(E_a-E_b)-(m_a-m_b)\Omega\big]^2}~,
\end{equation}
where $\Omega$ is the orbital frequency. The transition states decay more slowly than $|1011\rangle$ grows with $|\Gamma_b|<\Gamma_a$. For the boson masses considered here  we find $\Gamma_{\rm transfer}<\Gamma_a$. The ratio $\Gamma_{\rm transfer}/\Gamma_a$ increases toward smaller $\alpha$, where the companion lies deeper inside the cloud in units of $r_c$.

The quadrupole couples $|1011\rangle$ to states with $\ell=2$.
The lowest such states have $n=3$ and an energy gap
$\Delta E\simeq 4\mu\alpha^2/9$ relative to $|1011\rangle$.  For an eccentric orbit, the $g$-th harmonic of the mean orbital frequency $\bar\Omega=2\pi/T$ is resonant when $g\bar\Omega=\Delta E$, which occurs at a semi-major axis~\cite{Cao:2024wby}
\begin{equation}
  x^{(g)}\simeq(1+q)^{1/3}\left(\frac{9g}{4}\right)^{2/3}\left(\frac{0.124}{\alpha}\right)^2~,
\end{equation}
in units of the present semi-major axis.

For most values of $\alpha$ considered $x^{(g)}>1$, thus these resonances were crossed earlier in the inspiral evolution. Their adiabaticity is set by the LZ parameter~\cite{Baumann:2019ztm,Cao:2024wby}
\begin{equation}
  z^{(g)}=\frac{|\eta^{(g)}|^2}{|g\,\dot{\bar\Omega}|}~,
\end{equation}
where $\eta^{(g)}$ is the $g$-th Fourier coefficient of the matrix element. For $z\ll1$  the transferred fraction is $\simeq2\pi z$.

For $|1011\rangle\to|321(-1)\rangle$ transition at $\alpha=0.1$  the largest
of the three tabulated LZ parameters is $1.51\times10^{-6}$, giving
a transferred fraction below $10^{-5}$ per crossing. We also consider
a cloud occupying $|2122\rangle$. The quadrupole couples this state
to the decaying $|31j0\rangle$ states with $j=0,1,2$, across the
smaller energy gap $\Delta E\simeq5\mu\alpha^2/72$. For the representative
transition $|2122\rangle\to|3100\rangle$ at $\alpha=0.2$  the largest
tabulated value is $z^{(1)}=1.33\times10^{-4}$, corresponding to a
transferred fraction of $8.4\times10^{-4}$. Thus, the first three
harmonics produce little depletion in either of the channels shown
in Tab.~\ref{tab:LZ_params}.

\begin{table}[t]
    \centering
    \begin{tabular}{c|c|c}
    \hline\hline
        $g$ & $z_{|321(-1)\rangle}^{(g)}(\alpha=0.1)$ & $z_{|3100\rangle}^{(g)}(\alpha=0.2)$ \\ \hline
        1 & $1.51\times 10^{-6}$ & $1.33\times 10^{-4}$ \\
        2 & $5.29\times 10^{-7}$ & $3.19\times 10^{-5}$ \\
        3 & $2.77\times 10^{-7}$ & $1.42\times 10^{-5}$ \\
            \hline\hline
    \end{tabular} 
\caption{Landau-Zener parameters of the first three harmonics for the $|1011\rangle\to|321(-1)\rangle$ transition at $\alpha=0.1$ and the $|2122\rangle\to|3100\rangle$ transition at $\alpha=0.2$ in OJ~287.}
\label{tab:LZ_params}
\end{table}

\subsection{Ionization}\label{sec:ionization}

The companion's tidal field can transfer a boson from a bound cloud
state to an unbound state, resulting in ionization. The ionization process removes
mass from the cloud and energy from the BH binary orbit 
~\cite{Baumann:2021fkf,Tomaselli:2023ysb}. We estimate the mass lost
from a $|1011\rangle$ cloud as the OJ~287 secondary spirals inward
from $a_{\rm far}=5r_c$ to the present semi-major axis $a_{\rm BH}$.
We adopt the saturated cloud benchmark $\beta=M_c/M_{\rm BH}=\alpha$
and include both ionization and GW emission in the orbital energy loss.

For an eccentric orbit of semi-major axis $a$ we define $x_a=a/r_c$.
The $g$-th harmonic of the mean orbital frequency
$\bar\Omega=\sqrt{M_t/a^3}=\mu\alpha^2\sqrt{1+q} x_a^{-3/2}$
supplies energy $g\bar\Omega$ to a boson. When this exceeds the
binding energy $\mu\alpha^2/(2n^2)$  the boson can escape with
dimensionless wavenumber~\cite{Cao:2024wby}
\begin{equation}
  \tilde{k}_g = k_g r_c
  = \left[2g\sqrt{1+q} x_a^{-3/2}-\frac{1}{n^2}\right]^{1/2}~.
\end{equation}
As the binary inspirals  successive harmonics cross their ionization
thresholds, producing steps in the orbit-averaged ionization power.

For the $|1011\rangle$ state the leading order tidal potential
$V_2$ in Eq.~\eqref{eq:V_star} acts on the hydrogen-like $1s$ orbital
and preserves the vector polarization. Following
Ref.~\cite{Cao:2024wby}, we consider the orbit-averaged power as
\begin{equation}
  P_{\rm ion}
  = \sqrt{1+q}\,\beta\alpha^3 x_a^{-3/2}
    \sum_{g,\ell,m}' \frac{g |\eta_{\ell m}^{(g)}|^2}{\tilde{k}_g}~,
\end{equation}
where $\eta_{\ell m}^{(g)}$ is the $g$-th Fourier coefficient of the
matrix element of $V_2$ between the initial orbital and the continuum
partial wave $(\ell,m)$, with the continuum normalization of
Ref.~\cite{Cao:2024wby}. The prime restricts the sum to positive
harmonics with $\tilde{k}_g^2>0$.

Ionization and dynamical friction both describe the transfer of
orbital energy to the cloud, and we compare the two computations~\cite{Baumann:2021fkf,Tomaselli:2023ysb}. For a scalar
cloud with $\alpha=0.2$ and $q=10^{-3}$, Ref.~\cite{Tomaselli:2023ysb}
found that the local dynamical friction estimate gives a power approximately
several times the ionization power. For the $|1011\rangle$ cloud in
OJ~287 we find comparable powers at $\alpha\gtrsim0.15$, with
$P_{\rm ion}$ larger than $\langle P_{\rm DF}\rangle$ in this regime.
At sufficiently small $\alpha$  the local drag estimate gives the
larger power. At the present semi-major axis  the $g=1$ channel is
open on the small $\alpha$ side of its threshold.

To calculate cloud depletion we use $P_{\rm ion}$ for the orbital power
transferred to the cloud and include the GW luminosity
$\langle P_{\rm GW}\rangle$ from Eq.~\eqref{eq:PGW}. Each boson
removed by the $g$-th harmonic carries away cloud rest mass $\mu$
at an orbital energy cost of $g\bar\Omega$. The positive cloud mass loss
rate is therefore~\cite{Cao:2024wby,Tomaselli:2025jfo}
\begin{equation}
  \dot M_{\rm ion}
  = -\left.\frac{dM_c}{dt}\right|_{\rm ion}
  = \sum_{g,\ell,m}' \frac{\mu}{g\bar\Omega}\,
      P_{{\rm ion},\ell m}^{(g)}~,
\end{equation}
where $P_{{\rm ion},\ell m}^{(g)}$ denotes the contribution of each
channel to $P_{\rm ion}$.

The orbital energy $E_{\rm orb}=-M_{\rm BH}M_2/(2a)$ decreases
through ionization and GW emission at the orbit-averaged rate
\begin{equation}
  -\frac{dE_{\rm orb}}{dt}
  = P_{\rm tot}
  = P_{\rm ion}+\langle P_{\rm GW}\rangle~.
\end{equation}
The semi-major axis therefore shrinks at a rate
\begin{equation}
  \left|\frac{da}{dt}\right|
  = \frac{2a^2 P_{\rm tot}}{M_{\rm BH}M_2}~.
\end{equation}
The total cloud mass lost as the binary inspirals from
$a_{\rm far}=5r_c$ to its present semi-major axis $a_{\rm BH}$ is
\begin{equation}\label{eq:del_M}
  \Delta M_c
  = \int_{a_{\rm BH}}^{a_{\rm far}}
    \frac{\dot M_{\rm ion}}{|da/dt|}\,da
  = \int_{a_{\rm BH}}^{a_{\rm far}}
    \frac{M_{\rm BH}M_2}{2a^2}
    \frac{\dot M_{\rm ion}}{P_{\rm tot}}\,da~.
\end{equation}
We evaluate the rates at fixed cloud mass to estimate the fractional
depletion.

\begin{figure}[t]
    \centering
    \includegraphics[width=\linewidth]{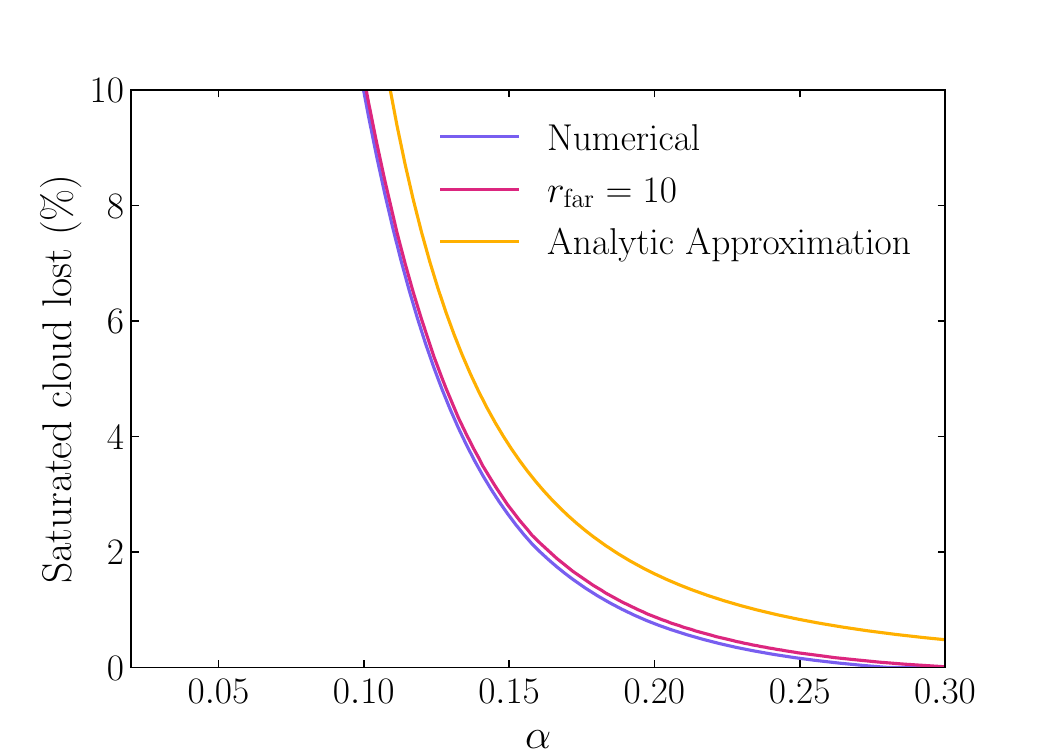}
    \caption{Fraction of an initially saturated $|1011\rangle$ cloud with $\beta=\alpha$ around the OJ~287 primary lost to ionization as the companion inspirals from $a_{\rm far}=5r_c$ to its present semi-major axis, as a function of $\alpha$. Shown are the numerical integral of Eq.~\eqref{eq:del_M}, the same calculation initiating from $a_{\rm far}=10r_c$ and the analytic estimate. Rates are evaluated at fixed cloud mass, which becomes less accurate for losses $\gtrsim10\%$, since the ionization power decreases as the cloud is depleted.}
    \label{fig:ionization_loss}
\end{figure}

An analytic estimate can be obtained when ionization dominates the orbital energy loss and the contributing harmonics lie near threshold with $\tilde k_g^2\ll1/n^2$. Then, $g\bar\Omega\simeq\mu\alpha^2/(2n^2)$ and  
\begin{equation}
    \dfrac{\dot M_{\rm ion}}{P_{\rm ion}}\simeq \dfrac{2n^2}{\alpha^2}~.
\end{equation}
For the
$|1011\rangle$ state with $n=1$ the Eq.~\eqref{eq:del_M} reduces to
\begin{equation}
  \Delta M_c \simeq
  \frac{qM_{\rm BH}^2}{\alpha^2}
  \left(\frac{1}{a_{\rm BH}}-\frac{1}{a_{\rm far}}\right)~.
\end{equation}
For $a_{\rm far}\gg a_{\rm BH}$ and $M_c=\alpha M_{\rm BH}$  the
fractional loss is then
\begin{equation}
  \frac{\Delta M_c}{M_c}
  \simeq \frac{qM_{\rm BH}}{\alpha^3 a_{\rm BH}}~.
\end{equation}

In Fig.~\ref{fig:ionization_loss} we display the fraction of an initially
saturated $|1011\rangle$ cloud lost to ionization as the binary
inspirals from $a_{\rm far}=5r_c$ to its present semi-major axis
$a_{\rm BH}$. The analytic estimate agrees reasonably well with the
numerical integral in Eq.~\eqref{eq:del_M} and lies above it, as
expected. Each open channel requires $g\bar\Omega\geq\mu\alpha^2/(2n^2)$ and
thus $\dot M_{\rm ion}/P_{\rm ion}\leq 2n^2/\alpha^2$, while GW emission
further reduces the time available for ionization. Increasing the
starting separation to $a_{\rm far}=10r_c$ changes the inferred loss
only slightly. The fractional loss exceeds $10\%$ for
$\alpha\lesssim0.1$, where the fixed cloud mass approximation becomes
less accurate.

 \begin{figure*}[t]
    \centering
    \includegraphics[width=0.48\textwidth]{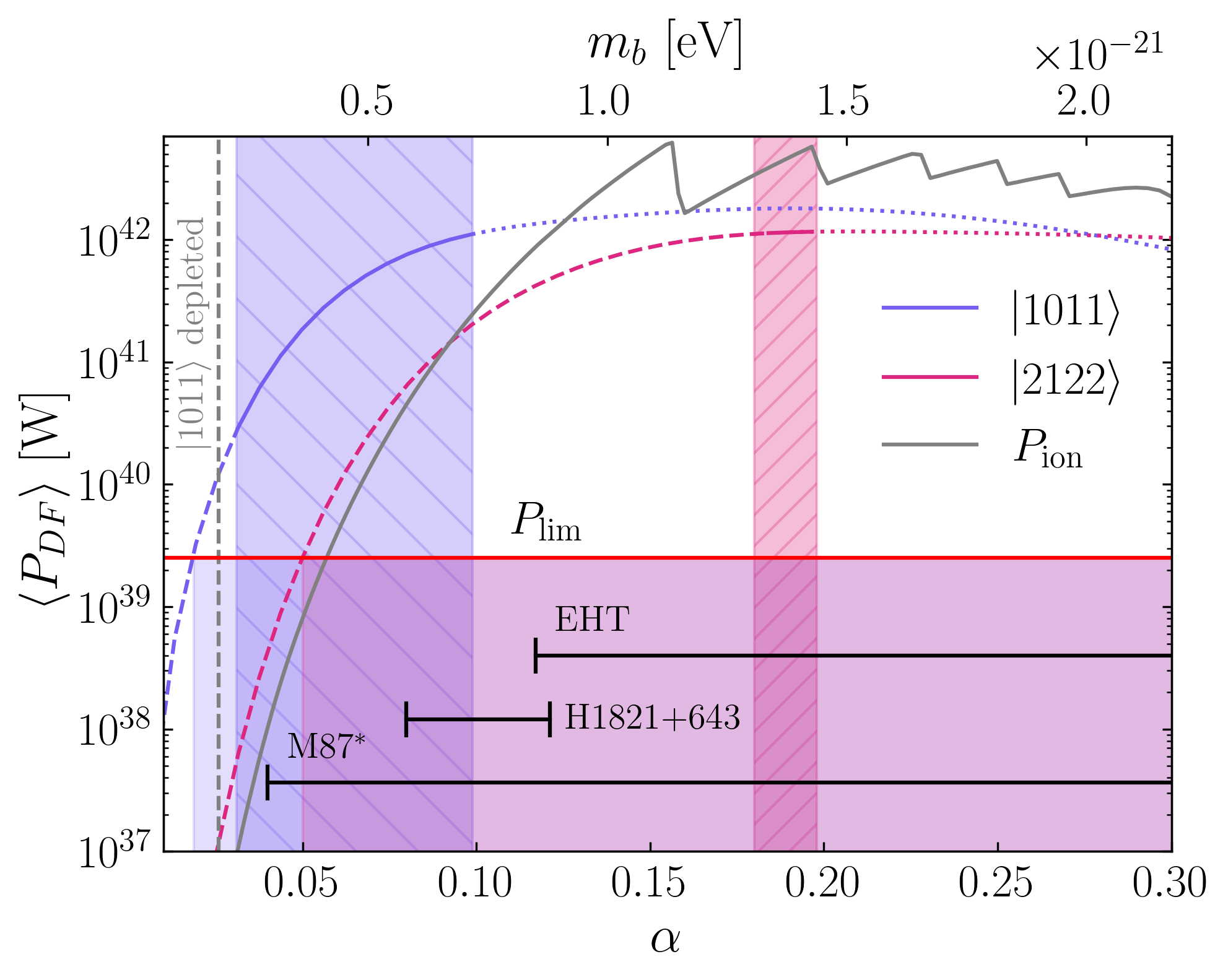}\hfill
    \includegraphics[width=0.49\textwidth]{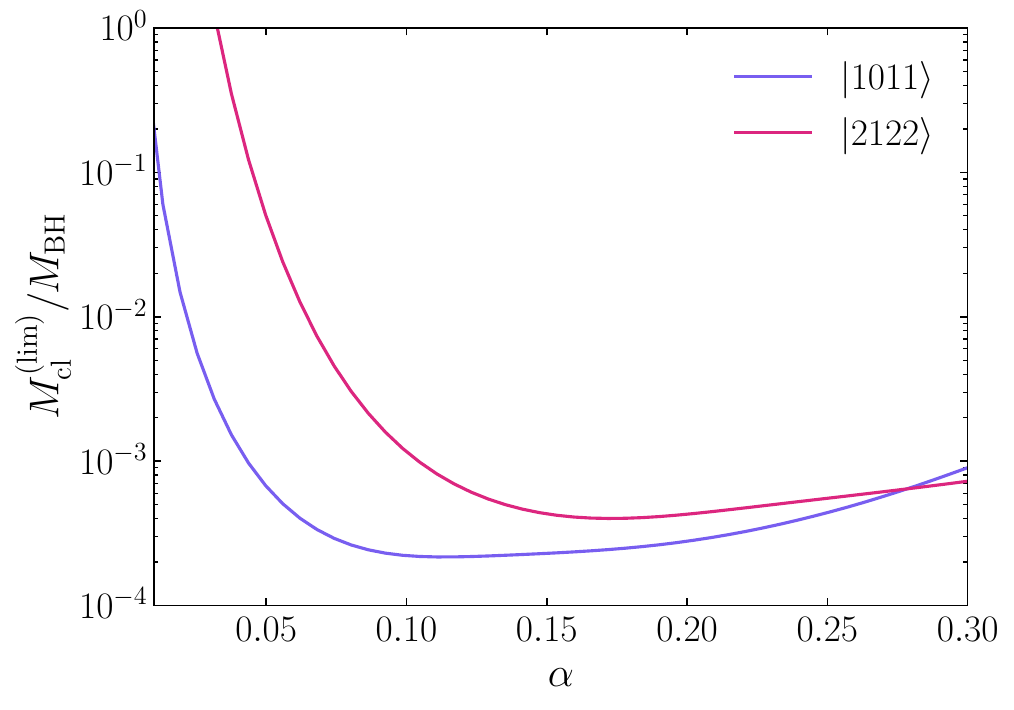}
    \caption{\textit{Left:} Averaged over orbit dynamical friction power
$\langle P_{\rm DF}\rangle$ in OJ~287 system as a function of
$\alpha=M_{\rm BH}\mu$ for the $|1011\rangle$ and $|2122\rangle$
vector clouds, assuming $M_c=\alpha M_{\rm BH}$. OJ~287 flare timing is consistent with  orbital decay driven by GW emission
~\cite{Deb:2025raq}. Drag curves above the horizontal line exceed
the adopted limit on additional dissipation 
$P_{\rm lim}=10^{-2}\langle P_{\rm GW}\rangle$. The shaded bands denote where each
state, treated independently, can grow to macroscopic occupation
within $\tau_U$ from an initial BH spin $\chi_i=1$ and remains
superradiant at the inferred spin $\chi=0.381$. Dashed segments lie
below the growth threshold and dotted segments lie above the
superradiance threshold. If $|1011\rangle$ saturates first  the
growth threshold for $|2122\rangle$ rises to $\alpha\simeq0.213$,
above its superradiance threshold of $\alpha\simeq0.198$.
The capped lines indicate vector boson spin-down bounds from M87$^*$~\cite{Davoudiasl:2019nlo} obtained using EHT
observations~\cite{EventHorizonTelescope:2019dse}, and the
H1821+643 and M87$^*$ bounds derived by Ref.~\cite{Stott:2020gjj}. The gray curve shows the ionization power $P_{\rm ion}$ for the $|1011\rangle$ state.
\textit{Right:} Maximum cloud mass fraction
$\beta_{\max}=M_c^{\max}/M_{\rm BH}$ allowed during   observations,
determined by $\langle P_{\rm DF}\rangle=P_{\rm lim}$ for each mode
profile. The limits reach $2.2\times10^{-4}$ for $|1011\rangle$
and $4.0\times10^{-4}$ for $|2122\rangle$, independently of the
cloud's formation history.}
    \label{fig:proca_drag}
\end{figure*}

\subsection{Depletion from Boson Annihilation}

A boson cloud can also lose mass through GW emission even in the absence of a companion
~\cite{Arvanitaki:2010sy,Baryakhtar:2017ngi}. For a real vector
field occupying a single bound state, the stress-energy tensor has
a component oscillating at $\omega_{\rm GW}=2\operatorname{Re}\omega$ 
corresponding to the annihilation of two bosons into gravitons. For the $|1011\rangle$ state the leading small $\alpha$
estimate of the emitted power is
$P_{\rm ann}\simeq60\alpha^{12}N^2/r_g^4$, where $N$ is the
occupation number~\cite{Baryakhtar:2017ngi}. The corresponding
annihilation coefficient is
\begin{equation}
  \Gamma_{\rm ann}
  = \frac{P_{\rm ann}}{N^2\omega_{\rm GW}}
  \simeq \frac{60\alpha^{12}}{r_g^4\omega_{\rm GW}}~.
\end{equation}
Since $\Gamma_{n\ell jm}=\operatorname{Im}\omega$ is the field
amplitude growth rate and each annihilation removes two bosons 
the occupation evolves as
\begin{equation}
  \frac{\dot N}{N}
  = 2\Gamma_{n\ell jm}-2\Gamma_{\rm ann}N~.
\end{equation}

At the inferred spin $\chi$ of the OJ~287 BH primary   we find
that superradiant growth of $|1011\rangle$ exceeds annihilation for
$\alpha\lesssim0.09$, even for the benchmark cloud mass
$M_c=\alpha M_{\rm BH}$. As $\alpha$ approaches
$\alpha^{(1)}(\chi)\simeq0.099$  the growth rate tends to zero 
and annihilation can dominate while the mode is still superradiant.
Above this threshold  absorption by the primary BH also depletes
the cloud.

Once superradiant growth ceases  the depletion time due to
annihilation alone follows from $\dot N=-2\Gamma_{\rm ann}N^2$.
For an initial occupation $N_0$  the solution is
$N(t)=N_0/(1+t/\tau_{\rm ann})$, where
$\tau_{\rm ann}=(2\Gamma_{\rm ann}N_0)^{-1}$ is the time for
the cloud to lose half its initial mass. Taking
$M_c\simeq\mu N_0=\alpha M_{\rm BH}$ gives
\begin{equation}
  \tau_{\rm ann}\simeq\frac{r_g}{60\alpha^{11}}
  \simeq 2.3\times10^3~{\rm yr}
  \left(\frac{M_{\rm BH}}{1.83\times10^{10}M_\odot}\right)
  \left(\frac{0.2}{\alpha}\right)^{11}~.
\end{equation}
Thus, for $\alpha\gtrsim0.1$, an initially saturated $|1011\rangle$
cloud can lose a substantial fraction of its mass on a timescale
short compared with $\tau_U$. At fixed $\alpha$, this timescale
increases inversely with the initial cloud mass.

The $|2122\rangle$ state remains superradiant at $\chi=0.381$ up
to $\alpha^{(2)}(\chi)\simeq0.198$. At equal occupation  the
flat space annihilation power for this state is suppressed by a
factor of $\sim10^{-3}\alpha^4$ relative to the flat-space power
for $|1011\rangle$~\cite{Baryakhtar:2017ngi}. The $|2122\rangle$
state also grows more slowly. Treating each mode separately and
taking $\chi_i=1$ we find that $|2122\rangle$ reaches macroscopic
occupation within $\tau_U$ only for $\alpha\gtrsim0.18$, see
 Fig.~\ref{fig:growth_time}. Prior spin extraction by
$|1011\rangle$ can further delay its growth. Consequently, for
$0.1\lesssim\alpha\lesssim0.18$ an earlier $|1011\rangle$ cloud
may have depleted while $|2122\rangle$ has had insufficient time
to grow. This leaves a gap in the boson mass limits inferred for
saturated clouds. On the other hand, the orbital decay bound on the cloud mass fraction
present during the observations $\beta=M_c/M_{\rm BH}$  also
applies in this interval.

\section{Constraints on Cloud and Vector Boson Mass}

The orbital decay of OJ~287 constrains the mass of a vector cloud
around the primary BH. For each assumed state profile and coupling
$\alpha$  the orbit-averaged dynamical friction power
$\langle P_{\rm DF}\rangle$ scales linearly with the cloud mass
fraction $\beta=M_c/M_{\rm BH}$. We therefore can determine the maximum
allowed fraction $\beta_{\max}$ by setting
$\langle P_{\rm DF}\rangle=P_{\rm lim}$, where
$P_{\rm lim}$ is the adopted
orbital decay criterion of Eq.~\eqref{eq:Plim}. The right panel of
Fig.~\ref{fig:proca_drag} displays $\beta_{\max}$ as a function of
$\alpha$. At the coupling of greatest sensitivity for each state,
we obtain $\beta_{\max}\simeq2.2\times10^{-4}$ for $|1011\rangle$
and $\beta_{\max}\simeq4.0\times10^{-4}$ for $|2122\rangle$.
These limits apply to the cloud mass present during the observations
for the specified density profile, independently of the primary's
initial spin or the cloud's formation history.

The left panel of Fig.~\ref{fig:proca_drag} instead shows the predicted drag
for the saturated cloud benchmark $M_c=\alpha M_{\rm BH}$. For this
normalization  $\langle P_{\rm DF}\rangle$ first exceeds $P_{\rm lim}$
at $\mu\simeq1.36\times10^{-22}$~eV for $|1011\rangle$ and
$\mu\simeq3.63\times10^{-22}$~eV for $|2122\rangle$. These crossings
give the lower edge of the sensitivity to a cloud of the assumed
mass. Interpreting the result as a constraint on $\mu$ also requires
that the mode grow within the relevant timescales and retain a mass
fraction above $\beta_{\max}$.

For $|1011\rangle$  the growth time from an initial spin $\chi_i=1$
exceeds $\tau_U$ at $\alpha\lesssim0.031$, while the mode ceases to
be superradiant at the inferred primary BH spin $\chi=0.381$ near
$\alpha\simeq0.10$. Within these two edge regimes,
the saturated cloud benchmark exceeds $P_{\rm lim}$ for
$\mu\simeq(2.3-7.2)\times10^{-22}$~eV. The dashed and dotted
portions of the curve indicate, respectively, where the growth time
exceeds $\tau_U$ and where the mode is no longer superradiant at the
inferred spin. The lower part of this interval is sensitive to cloud
survival. For $\alpha\lesssim0.1$ our static cloud mass calculation
estimates ionization losses above $10\%$. The exclusion at a given $\mu$ holds
if the surviving cloud mass fraction exceeds the value in the
right panel. At small $\alpha$ the local dynamical friction
calculation also predicts a larger power than the ionization
calculation, thus the quantitative limit in this regime depends on
the drag.

For $|2122\rangle$  the corresponding interval is
$0.18\lesssim\alpha\lesssim0.198$  or
$\mu\simeq(1.3-1.44)\times10^{-21}$~eV, when the state is
treated independently. The lower edge follows from the time needed
for growth at $\chi_i=1$ and the upper edge from the superradiance
condition at $\chi=0.381$. If $|1011\rangle$ first grows to
saturation and spins down the primary BH our sequential growth
estimate raises the $|2122\rangle$ growth threshold to
$\alpha\simeq0.213$, above the upper edge of this interval.
The quoted $|2122\rangle$ mass window therefore applies if the
mode is independently populated. The limit on $\beta$ applies
whenever a cloud with this profile is present.

For comparison, the spin  of the OJ~287 primary BH also constrains vector bosons
whose modes remain superradiant at the inferred spin $\chi=0.381$ and
grow to macroscopic occupation within relevant timescales $\tau_{\rm BH}$ 
~\cite{Arvanitaki:2010sy,Arvanitaki:2014wva,Baryakhtar:2017ngi,Cardoso:2018tly}.
Taking $\tau_{\rm BH}=\tau_U$ and $\ln(\Delta\chi M_{\rm BH}^2)\simeq220$,
we find spin-down regimes of $(2.3-7.2)\times10^{-22}$~eV for
$|1011\rangle$ and $(1.3-1.44)\times10^{-21}$~eV for $|2122\rangle$,
treating each mode separately. A shorter growth time available to the
cloud narrows these intervals and can close the $|2122\rangle$ window.
Ref.~\cite{Zu:2020whs} adopted the Salpeter time
 of $4.5\times10^7$~yrs to constrain superradiant vector states from OJ~287 spin-down, and compilation of Ref.~\cite{Stott:2020gjj} gives the same upper edge we obtain for $|1011\rangle$.
Under our growth assumptions  the spin-down intervals closely overlap
those inferred from dynamical friction for saturated clouds. However, our results extend beyond the spin-down bounds that do not probe extended mass distributions of boson clouds. Our
orbital decay analysis also bounds the present cloud mass fraction
$M_c/M_{\rm BH}$ at boson masses beyond the reach of the primary BH's spin. For each assumed cloud state distribution profile  this bound is independent of
its formation history.

Spin-down and dynamical friction constrain different properties of
the system. The spin-down intervals depend on whether a cloud growing
from a small initial occupation could have extracted sufficient spin
within $\tau_{\rm BH}$. However, for example, accretion of ambient vector DM can also
produce a vector overdensity independently of superradiance
~\cite{Hancock:2025ois} and can affect the spin evolution of a
rotating BH~\cite{Hancock:2026ijo}. On the other hand, for each considered  density profile 
dynamical friction places a separate upper bound on the cloud mass
present during the observations, regardless of how the cloud formed.
This bound remains applicable even if the primary's spin history is
uncertain or its measured spin provides no boson mass constraint.

\section{Conclusions}

Analyzing the orbital decay of OJ~287 we constrained the mass of an
ultralight vector cloud around the primary BH through the dynamical
friction it exerts on the companion BH. To our knowledge, these are the
first observational constraints on ultralight vector clouds from
dynamical friction in a supermassive BH binary. In the adopted binary
model  the flare timing is consistent with GW-driven orbital decay.
Requiring the additional drag power to remain sub-percent level of the
orbit-averaged GW luminosity gives $M_c/M_{\rm BH}\lesssim
2.2\times10^{-4}$ for $|1011\rangle$ and
$M_c/M_{\rm BH}\lesssim4.0\times10^{-4}$ for $|2122\rangle$,
each at the coupling of greatest sensitivity for that state.

For the saturated cloud benchmark $M_c=\alpha M_{\rm BH}$  the
predicted drag exceeds the adopted limit over
$\mu\simeq(2.3-7.2)\times10^{-22}$~eV for $|1011\rangle$
within the range selected by our superradiant growth and spin
conditions. Interpreting this interval as a boson mass exclusion
requires the cloud to retain a mass fraction above $\beta_{\max}$
during the observations. Ionization makes this condition particularly
relevant toward the lower parameter range. An independently populated
$|2122\rangle$ cloud can probe
$\mu\simeq(1.3-1.44)\times10^{-21}$~eV under the same
saturated-cloud assumption. In our sequential growth estimate,
prior spin extraction by $|1011\rangle$ leaves too little time for
$|2122\rangle$ to grow to macroscopic occupation in this interval.

Our analysis demonstrates that orbital decay thus complements BH spin-down as a probe of ultralight
vectors. Spin-down bounds depend on the inferred BH spin and the relevant timescales available for spin extraction. For each assumed vector cloud state profile  the
orbital-decay bound limits the cloud mass present during the
observations independently of its formation history. It therefore
also applies at boson masses for which the primary's spin alone
provides no constraints.

~\newline
\textbf{Acknowledgments.}
The work was supported by the World Premier International Research Center Initiative (WPI), MEXT, Japan. V.T. acknowledges support in part by the MEXT SPReAD Grant No. 26304205.

\appendix

\begin{figure}[t]
    \centering
    \includegraphics[width=\linewidth]{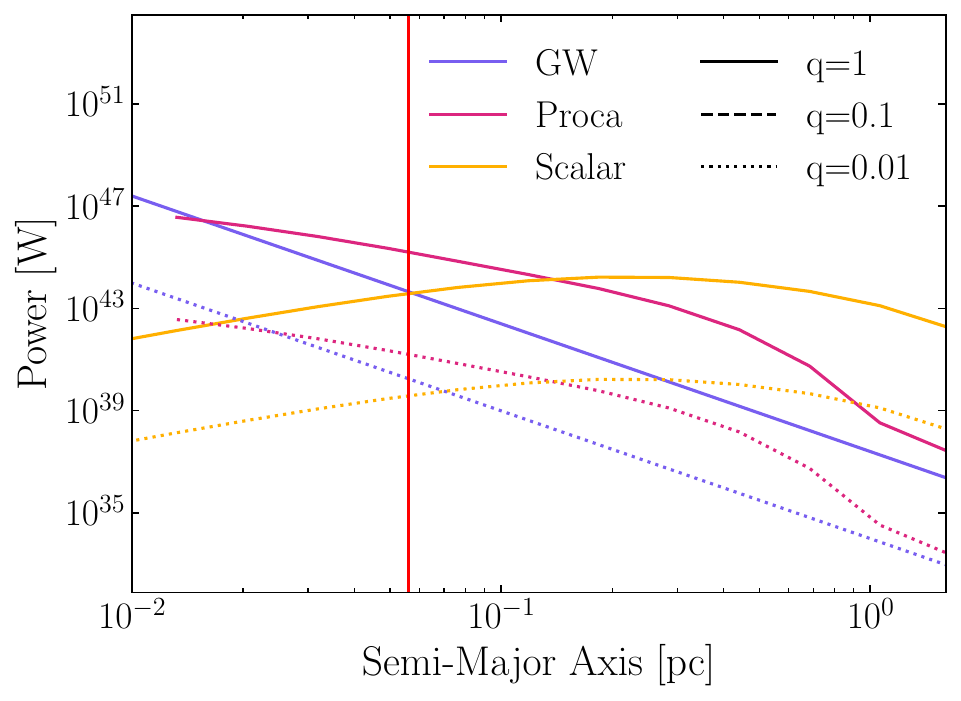}
    \caption{Orbital energy loss rates from GW emission and from dynamical friction
in scalar and Proca clouds as functions of the binary semi-major axis
$a$ during the final few pc of inspiral evolution. We consider
$M_{\rm BH}=10^{10}M_\odot$ and $\mu=10^{-21}$~eV. At the present
semi-major axis of OJ~287 (red line)  the Proca cloud produces the
largest drag power, while the scalar cloud drag power is comparable
to the GW luminosity. Near $a\sim1$~pc, where the binary spends much
of its inspiral time in this model, the scalar cloud appreciably
enhances the orbital energy loss.}
    \label{fig:final_pc}
\end{figure}

\section{Normalizing the Cloud Mass}\label{sec:norm}

The normalization of the cloud's energy density is determined by the total cloud mass.
Namely, we fix the field amplitude $\mathcal{A}_0$ by requiring that the
time-averaged energy density integrate to the specified cloud mass 
$M_c=\int \rho d^3x$. For the saturated cloud benchmark we take
$M_c=\alpha M_{\rm BH}$. This is a characteristic mass scale for a
cloud grown from a rapidly spinning BH. The mass attained depends on
the angular momentum extracted before the mode reaches the
superradiance threshold, $\operatorname{Re}\omega=m\Omega_H$ 
~\cite{Tsukada:2018mbp,East:2017ovw}.

The drag depends on the density along the companion's orbit, whereas
the normalization also depends on the field at smaller radii that could be far away from the companion's location. We
therefore include the intermediate region profile in the mass
integral. For the electric Proca modes considered here, the
leading order radial solution in this region is~\cite{Baumann:2019eav}
\begin{equation}
  R^{\rm int}_0(y)
  = \mathcal{C} y^{-\lambda_0}
  + \mathcal{D} y^{\lambda_0-1}
    \left[\lambda_0^2(2\lambda_0+1)+(2\lambda_0-1)y^2\right]~,
\end{equation}
where $y=\mu(r-r_+)$ and $\lambda_0=-j=-(\ell+1)$ for both
$|1011\rangle$ and $|2122\rangle$. In our numerical prescription,
we determine $\mathcal{C}$ and $\mathcal{D}$ by matching the radial
function and its derivative with respect to $r$ to the far region
solution at $r=r_g/\alpha=\mu^{-1}$. We then fix the overall
amplitude using the mass integral above. Including the
intermediate region correction changes our results by less than
one percent over the range of $\alpha$ considered.

\section{Scalar and Vector Drag Along   Inspiral}

For the cloud states and binary parameters considered here  the Proca
cloud is more compact than the scalar cloud and its dynamical friction
becomes appreciable only at sub-parsec separations.
Fig.~\ref{fig:final_pc} shows that the scalar cloud enhances orbital
energy loss at larger separations, where the binary spends more time
during its inspiral. The drag power from the Proca cloud peaks later 
at smaller separations  and removes less orbital energy over the
inspiral. The different radial extents of scalar and vector clouds can therefore
make dynamical friction important at different stages of the final
parsec of a supermassive BH binary inspiral.

\bibliography{references}

\end{document}